\documentclass[11pt,reqno]{amsart}
\pdfoutput=1
\usepackage{geometry}
\usepackage[margin=10mm]{caption}
\usepackage{comment}
\usepackage[utf8]{inputenc}
\usepackage[english]{babel}
\usepackage{enumitem}
\usepackage{amssymb, amsmath, amsthm, amsfonts, eucal, mathalpha, mathrsfs, yfonts, lmodern, slashed, microtype}
\usepackage[sorting=none, backend=biber, natbib=true, style=numeric-comp]{biblatex}
\usepackage{array, booktabs}
\usepackage{graphicx, subcaption, tikz, tikz-cd}
\usetikzlibrary{angles, quotes, calc, shapes.geometric}
\usepackage{csquotes, hyperref}
\hypersetup{colorlinks = false , citecolor=orange, linkcolor=orange, linkbordercolor = orange, citebordercolor = orange, urlbordercolor = orange}
\usepackage{tikz}
\usepackage{tikz-3dplot}
\usepackage{tikz-cd}
\usepackage{xcolor}
\usepackage{adjustbox}

\definecolor{citecolor}{rgb}{0.0, 0.45, 0.45}
\definecolor{emphcolor}{rgb}{0.8, 0.0, 0.0}
\definecolor{metacolor}{rgb}{0.58, 0.0, 0.83}

\makeatletter
\def\thm@space@setup{\thm@preskip=14pt plus 3pt minus 3pt \thm@postskip=\thm@preskip}
\makeatother
\theoremstyle{definition}
\newtheorem{theorem}{Theorem}[section]
\newtheorem{definition}[theorem]{Definition}

\newtheorem{prop}[theorem]{Proposition}
\newtheorem{lemma}[theorem]{Lemma}

\newtheorem{remark}[theorem]{Remark}

\newcommand{\beq}{\begin{equation}}
\newcommand{\eeq}{\end{equation}}
\newcommand{\bqa} {\begin{eqnarray}}
\newcommand{\eqa} {\end{eqnarray}}
\numberwithin{equation}{section}
\def\[#1\]{%
  \begin{equation}\begin{gathered}#1\end{gathered}\end{equation}%
}

\newcommand{\p}{\partial}

\renewcommand\Im{\operatorname{Im}}
\def \l {\left(}
\def \r {\right)}
\def \lal {\langle}
\def \ral {\rangle}

\DeclareMathOperator{\Aut}{Aut}
\DeclareMathOperator{\Ad}{Ad}

\DeclareMathOperator{\Id}{Id}

\DeclareMathOperator{\Tr}{Tr}

\makeatletter
\newcommand{\colim@}[2]{%
  \vtop{\m@th\ialign{##\cr
    \hfil$#1\operator@font colim$\hfil\cr
    \noalign{\nointerlineskip\kern1.5\ex@}#2\cr
    \noalign{\nointerlineskip\kern-\ex@}\cr}}%
}
\newcommand{\colim}{%
  \mathop{\mathpalette\colim@{\rightarrowfill@\textstyle}}\nmlimits@
}
\makeatother

\newcommand{\NN}{{\mathbb N}}

\newcommand{\ZZ}{{\mathbb Z}}
\newcommand{\RR}{{\mathbb R}}

\newcommand{\cstar}[1]{{\mathcal{#1}}}

\newcommand{\hilb}[1]{{\mathcal #1}}
\newcommand{\interior}[1]{{\kern0pt#1}^{\mathrm{o}}}
\newcommand{\ql}[1]{{\mathcal{#1}}}

\newcommand{\Mat}{{\mathsf{Mat}}}

\newcommand{\Brgr}{{\text{Br}}}

\makeatletter
\def\l@subsection{\@tocline{2}{0pt}{2pc}{6pc}{}} \makeatother

\usetikzlibrary{decorations.pathreplacing}
\usetikzlibrary{positioning, fit, backgrounds}

\usetikzlibrary{arrows.meta}

\title{Chiral central charge from modular flow}

\author{Nikita Sopenko}
\address{Harvard University, Center of Mathematical Sciences and Applications, Cambridge, MA 02138, USA}

\date{\today}

\begin{document}

\begin{abstract}
We define an index for algebras of observables of one-dimensional quantum systems that provides an obstruction to lattice realization. It coincides with the chiral central charge $c_-$ for holomorphic conformal field theories, but is defined more generally when no symmetries are present. Physically, this index measures the energy current for an entanglement Hamiltonian associated with the system. Due to a relation between algebras of observables and invertible phases of matter in one dimension higher, it also provides a microscopic definition of the invariant of two-dimensional invertible phases.
\end{abstract}

\maketitle

\tableofcontents

\section{Introduction}

One way to describe a quantum mechanical system is to specify its algebra of observables and its symmetries\footnote{For example, time-translation symmetry determines the Hamiltonian of the system, space-translation symmetry determines the momentum, internal symmetries determine the conserved charges, etc.}. When the system is extended in space, its algebra of observables has an additional structure of {\it locality}, which can be encoded by specifying the subalgebras of observables localized on given regions in space.

The simplest instance of this structure appears in quantum lattice systems. In this case, we associate an algebra of observables to each site, and the algebra of a given region is just the tensor product of the algebras of the sites inside this region. In particular, the algebra of observables of a union of disjoint regions factorizes into the tensor product of the algebras of these regions. That's why such algebras are often called {\it tensor product algebras}.

In quantum field theory (QFT), this property does not hold in general for the usual assignment of algebras to open regions of a Euclidean space\footnote{In this paper, we work in the Hamiltonian formalism and associate algebras to regions of Euclidean space on a given time-slice, rather than regions of Minkowski space.}. If two regions touch each other, the factorization fails because of the UV divergences of the mutual entanglement between them. However, it has been shown recently in \cite{JST,shao2026exact} that the algebras of observables of many QFTs can be identified with the algebras of observables of lattice systems once a slightly weaker notion of equivalence is used, called {\it bounded spread isomorphism}, which preserves localization of observables only up to a finite distance. This provides a generalization of the usual split property \cite{buchholz1987universal} and is consistent with the expectation that such field theories can be efficiently approximated by lattice systems. It was also argued in \cite{JST} that for some QFTs there is a global obstruction to such an identification. For (1+1)d QFTs, this obstruction is believed to be the gravitational anomaly \cite{AlvarezGaumeWitten1984}, which is measured by the chiral central charge $c_-$.

The relation between the obstruction to factorization and the chiral central charge is mysterious for the following reason. The usual definition of the gravitational anomaly assumes that the theory admits a coupling to background geometry and measures an obstruction to diffeomorphism invariance. In contrast, the question about factorization of algebras of observables can be formulated without specifying any spacetime symmetries or dynamics. Thus, if the two are related, one can ask if there is a purely algebraic definition of $c_-$ which does not assume any spacetime symmetries.

Essentially the same question was asked in \cite{Kitaev_2006} (see also \cite{Kapustin_2020}) in a closely related context of the classification of gapped phases of 2d systems, whose edge modes under favorable circumstances can be effectively described by field theory. It was argued that the chiral central charge determines the energy current along the edge at small but finite temperatures \cite{KaneFisher1997}, and the notion of energy current does not rely on any spatial symmetry. This idea was used in \cite[Appendix~D]{Kitaev_2006} to formally express $c_-$ through the bulk gapped Hamiltonian of a two-dimensional system. However, it is hard to show that this formal expression is well-defined as it requires proving locality of the entanglement Hamiltonian. Another conjectural formula for $c_-$ in terms of the bulk wave-function has been proposed in \cite{KimShiKatoAlbert2022} (see also \cite{ZouShiSorceLimKim2022, Fan2022}). This formula is well-defined, but it does not provide an invariant of the phase, as systems in a trivial phase can have a non-vanishing value \cite{LevinGass}.

Motivated by these ideas, in this paper we define the chiral central charge $c_-(\ql{A})$ of an arbitrary invertible bosonic quasi-local algebra $\ql{A}$ over $\ZZ$ or $\RR$ (Section \ref{sec:definition}). We believe that such an algebra can be associated with any genuine bosonic $(1+1)$-dimensional QFT \cite{JST}. In that case, our construction provides a definition of the gravitational anomaly of $(1+1)$d QFTs purely in terms of the algebra of observables without using spatial symmetries. The essential ingredient is the modular flow of von Neumann algebras, which plays the role of the evolution generated by the entanglement Hamiltonian, and its spatial factorization into automorphisms acting on the two half-lines, which replaces the locality of the entanglement Hamiltonian. This provides a rigorous formulation of the ideas from \cite{Kitaev_2006}.

In the language of \cite{JST}, our definition gives a homomorphism $\Brgr(\ZZ) \to \RR$ (Theorem \ref{thm:cDef}) that coincides with the central charge for holomorphic conformal nets (Proposition \ref{prop:cft}). Since $\Brgr(\ZZ)$ is isomorphic to the group of invertible phases of 2d bosonic systems \cite{JST}, it is also an invariant of such phases.

An alternative approach to the definition of the chiral central charge has been developed in \cite{sopenko2024, sopenko2025reflection}. It is based on the anomaly of the symmetry that permutes several copies of the system, which conjecturally\footnote{This conjecture is based on the fact that the permutation group anomaly detects $c_- \bmod 24$ for algebras coming from holomorphic conformal nets \cite{johnson2019moonshine,Bischoff2020AnomaliesCyclicPermutationOrbifolds,evans2022reconstruction}.} determines $c_- \bmod 24$, and its refinement by reflection positivity, which conjecturally determines $c_-$ itself.

\subsection{Physical intuition} \label{sec:heuristic} Before giving a mathematical definition, we explain heuristically why modular flow is related to the chiral central charge. All the formulas in this section are formal. We provide a proper mathematical description in the main text.

A state of a quantum mechanical system with a finite-dimensional Hilbert space $\hilb{H}$ is described by a density matrix $\rho$. When the state is generic, $\rho$ has full rank and defines a positive operator
\beq
K = - \log \rho
\eeq
often called \emph{entanglement Hamiltonian}. This Hamiltonian generates a canonical unitary evolution $X \to \rho^{it} X \rho^{-it}$ of operators $X$ acting on $\hilb{H}$ known as the \emph{modular flow}. 

Suppose now that $\rho$ describes a mixed state of a one-dimensional system with short-range correlations. It is natural to expect, though hard to characterize under which conditions, that $K$ is local. In particular, we can decompose
\beq \label{eq:heuristicAB}
K = K_A + K_B ,
\eeq
where $K_A$, $K_B$ are supported near the left $(-\infty,0]$ and the right $[0,\infty)$ half-lines, respectively. The flow of energy associated with $K$ from the left to the right is measured by the rate at which $K_B$ grows under the evolution $e^{i K t} K_B e^{-i K t}$ generated by $K$:
\beq \label{eq:heuristiccurrent}
J^K = i \Tr \bigl( \rho \, [K_A, K_B] \bigr).
\eeq
We can call it \emph{entanglement current}. It does not depend on the details of the decomposition in Eq.~(\ref{eq:heuristicAB}). Indeed, if we move a local operator $\Delta K$ from $K_B$ to $K_A$, then $J^K$ changes by $i \Tr(\rho \, [\Delta K, K])$, which vanishes.

When our one-dimensional system is a conformal field theory in a thermal state, the entanglement Hamiltonian is the Hamiltonian divided by the temperature, and $J^K$ is the energy current divided by the square of the temperature. Therefore, we have
\beq
J^K = 2 \pi \frac{c_-}{24}.
\eeq
Since $J^K$ is formulated purely in terms of entanglement, it should be robust to any deformations of the system breaking spatial symmetries as suggested in \cite{Kitaev_2006}. The main challenge is to justify the locality of the entanglement Hamiltonian, and in this paper, we achieve a version of it using the operator-algebraic framework. We explain how $J^K$ is related to our definition in Remark \ref{rem:current}.

\subsection{Acknowledgments}

I'd like to thank Corey Jones, Anton Kapustin, Alexei Kitaev and Ryan Thorngren for discussions related to the subject of the paper.

\subsection{Statement on AI usage}
While we had the idea of the definition of the index for a while and could construct the phase factor valued invariant for any $t \in \RR$, the proof that our phase factor depends continuously on $t$ and therefore defines an $\RR$-valued invariant has been obtained by ChatGPT Astra 6.3 (see Section \ref{sec:continuity}). Assistance on many details was also provided by Claude Opus 5.5.

\section{Chiral central charge} \label{sec:definition}

\subsection{Quasi-local algebras} \label{sec:qla}

One way to encode the structure of locality on algebras of observables is the notion of a {\it quasi-local algebra} \cite{HaagKastler1964}. We use the same definitions as in \cite{JST} which we recall below. In this paper, we only consider bosonic quasi-local algebras.

\begin{definition} \label{def:qla}
Let $X$ be a metric space. A {\it quasi-local algebra} over $X$ is a unital $C^*$-algebra $\ql{A}$ with a net $\{\ql{A}_U\}$ of separable von Neumann subalgebras labeled by bounded subsets $U \subset X$ with a common identity, such that
\begin{itemize}
    \item if $U \subseteq V$, then $\ql{A}_U \subseteq \ql{A}_V$;
    \item $\ql{A}$ is the norm completion of the union $\bigcup_{U} \ql{A}_U$;
    \item for $U \cap V = \emptyset$, the algebras $\ql{A}_U$ and $\ql{A}_V$ commute.
\end{itemize}
\end{definition}

\noindent
In this paper, we only consider one-dimensional systems with $X = \ZZ$ or $X = \RR$ with the standard metric. For $U \subset X$ and $\ell \geq 0$, we denote by $U^{+\ell}$ the set of points of $X$ at distance at most $\ell$ from $U$. A state on $\ql{A}$ is {\it locally normal} if its restrictions to all $\ql{A}_U$ are normal.

By a tensor product of von Neumann algebras, we always mean the spatial tensor product and denote it by $\otimes$. The tensor product of quasi-local algebras $\ql{A}$ and $\ql{B}$ is the quasi-local algebra $\ql{A} \otimes \ql{B}$ with $(\ql{A} \otimes \ql{B})_U = \ql{A}_U \otimes \ql{B}_U$.

A map $\iota: \ql{A} \to \ql{B}$ between quasi-local algebras has {\it spread} $\ell$ if $\iota(\ql{A}_U) \subset \ql{B}_{U^{+\ell}}$ for any bounded $U \subset X$. A {\it bounded spread isomorphism} is a $*$-isomorphism $\iota: \ql{A} \to \ql{B}$ such that $\iota$, $\iota^{-1}$ have bounded spread and induce normal maps $\ql{A}_U \to \ql{B}_{U^{+\ell}}$, $\ql{B}_U \to \ql{A}_{U^{+\ell}}$ for some $\ell \geq 0$ and all $\ql{A}_U$, $\ql{B}_U$, respectively. A bounded spread isomorphism from $\ql{A}$ to itself is called a bounded spread automorphism of $\ql{A}$.

The {\it product algebra} $\Mat(\ZZ)$ is the quasi-local algebra with $\Mat(\ZZ)_U = B \bigl( \bigotimes_{j \in U} \hilb{H}_j \bigr)$ for separable infinite-dimensional Hilbert spaces $\hilb{H}_j$, $j \in \ZZ$. A quasi-local algebra $\ql{A}$ over $\ZZ$ is {\it stable} if $\ql{A} \otimes \Mat(\ZZ)$ is bounded spread isomorphic to $\ql{A}$. The algebra $\ql{A} \otimes \Mat(\ZZ)$ is stable for any $\ql{A}$.

A quasi-local algebra $\ql{A}$ over $\ZZ$ is {\it invertible} if there exist a quasi-local algebra $\tilde{\ql{A}}$ and a bounded spread isomorphism $\iota: \ql{A} \otimes \tilde{\ql{A}} \to \Mat(\ZZ)$. We call $\tilde{\ql{A}}$ an {\it inverse} of $\ql{A}$. Replacing $\tilde{\ql{A}}$ by $\tilde{\ql{A}} \otimes \Mat(\ZZ)$, we can assume that $\tilde{\ql{A}}$ is stable. Quasi-local algebras $\ql{A}$ and $\ql{B}$ are {\it Brauer equivalent} if $\ql{A} \otimes \Mat(\ZZ)$ and $\ql{B} \otimes \Mat(\ZZ)$ are bounded spread isomorphic. The Brauer equivalence classes of invertible quasi-local algebras form an abelian group $\Brgr(\ZZ)$ called the {\it Brauer group}, with the product $[\ql{A}] \cdot [\ql{B}] = [\ql{A} \otimes \ql{B}]$, the unit $[\Mat(\ZZ)]$ and the inverse $[\ql{A}]^{-1} = [\tilde{\ql{A}}]$.

For a quasi-local algebra $\ql{A}$ over $\RR$, we denote the {\it discretization} of $\ql{A}$ by $\ql{A}^{\text{dis.}}$. By this we mean the quasi-local algebra $f_* \ql{A}$ over $\ZZ$ for the map $f: \RR \to \ZZ$, $x \mapsto \lfloor x + 1/2 \rfloor$ defined via $(f_* \ql{A})_U := \ql{A}_{f^{-1}(U)}$. We say that $\ql{A}$ is invertible if $\ql{A}^{\text{dis.}}$ is invertible.

\subsection{Modular automorphisms} \label{sec:modular}

Let us recall some basic facts from Tomita-Takesaki theory. For any von Neumann algebra $\cstar{M}$ and a faithful normal state $\omega$ on it, there is a natural one-parameter family of automorphisms $\sigma^{(\omega)}_t$ of $\cstar{M}$ known as {\it modular flow}. It is defined in the following way.

Suppose $\cstar{M}$ acts on a Hilbert space $\hilb{H}$ with a cyclic and separating vector $\Omega$ and $\omega(x) = \lal \Omega, x \Omega \ral$. Let $S_{\omega}$ be the {\it Tomita operator}, which is the closure of the antilinear operator defined by
\beq
S_{\omega} \, a \Omega = a^* \Omega, \qquad a \in \cstar{M} .
\eeq
The {\it modular operator} for $(\cstar{M},\hilb{H},\Omega)$ is the positive self-adjoint operator
\beq
\Delta_{\omega} = S_{\omega}^* S _{\omega},
\eeq
and the modular flow for the state $\omega$ is defined by
\beq
\sigma^{(\omega)}_t(a) = \Delta_{\omega}^{it} \, a \, \Delta_{\omega}^{-it}, \qquad a \in \cstar{M}.
\eeq
It does not depend on the choice of $\hilb{H}$, $\Omega$ and only depends on $\omega$. For an automorphism $\alpha \in \Aut(\cstar{M})$, the modular flows of the states $\omega$ and $\omega \alpha$ are related by
\beq \label{eq:flowcovariance}
\sigma^{(\omega \alpha)}_t = \alpha^{-1} \, \sigma^{(\omega)}_t \, \alpha, \qquad t \in \RR .
\eeq

Any faithful normal state $\psi$ on $\cstar{M}$ is a vector state $\psi(a) = \lal \Psi, a \, \Psi \ral$, $a \in \cstar{M}$ for a vector $\Psi \in \hilb{H}$. The {\it relative Tomita operator} $S_{\psi|\omega}$ is the closure of the antilinear operator
\beq
S_{\psi|\omega} \, a \Omega = a^* \Psi, \qquad a \in \cstar{M} .
\eeq
The {\it relative modular operator} of $\psi$ with respect to $\omega$ is the positive self-adjoint operator
\beq
\Delta_{\psi|\omega} = S^*_{\psi|\omega} S_{\psi|\omega} .
\eeq
It does not depend on the choice of $\Psi$, and $\Delta_{\omega|\omega} = \Delta_{\omega}$. The modular flow of $\psi$ is given by
\beq \label{eq:relmodflow}
\sigma^{(\psi)}_t(a) = \Delta^{it}_{\psi|\omega} \, a \, \Delta^{-it}_{\psi|\omega}, \qquad a \in \cstar{M} .
\eeq
\begin{remark}
When $\cstar{M}$ is $B(\hilb{H}) \otimes 1$ and the states $\omega$, $\psi$ are described by density matrices $\rho$, $\sigma$ on $\hilb{H}$, we have
\beq
\Delta_{\omega} = \rho \otimes \rho^{-1} = e^{-K_{\omega} \otimes 1 + 1 \otimes K_{\omega}},
\eeq
\beq
\Delta_{\psi|\omega} = \sigma \otimes \rho^{-1} = e^{-K_{\psi} \otimes 1 + 1 \otimes K_{\omega}},
\eeq
for entanglement Hamiltonians $K_{\omega}, K_{\psi}$.
\end{remark}

The modular flows $\sigma^{(\omega)}_{t}$, $\sigma^{(\psi)}_{t}$ are related by inner automorphisms:
\beq \label{eq:connescocycle}
\sigma^{(\psi)}_t(a) = \bigl( \Delta^{it}_{\psi|\omega} \Delta^{-it}_{\omega} \bigr) \, \sigma^{(\omega)}_t(a) \, \bigl( \Delta^{it}_{\psi|\omega} \Delta^{-it}_{\omega} \bigr)^*, \qquad a \in \cstar{M} ,
\eeq
where the unitaries $\bigl( \Delta^{it}_{\psi|\omega} \Delta^{-it}_{\omega} \bigr) \in \cstar{M}$ are known as the {\it Connes cocycle} \cite{Takesaki2003II}. The Connes cocycle satisfies the following chain rule \cite{Connes1973}: for faithful normal states $\phi$, $\psi$, $\omega$ on $\cstar{M}$, we have
\beq \label{eq:chainrule}
\bigl( \Delta^{it}_{\phi|\omega} \Delta^{-it}_{\omega} \bigr) = \bigl( \Delta^{it}_{\phi|\psi} \Delta^{-it}_{\psi} \bigr) \, \bigl( \Delta^{it}_{\psi|\omega} \Delta^{-it}_{\omega} \bigr), \qquad t \in \RR,
\eeq
where $\Delta_{\phi|\psi}$ and $\Delta_{\psi}$ are defined in the same way as above using a cyclic and separating vector $\Psi$ instead of $\Omega$. The Connes cocycle is also covariant under automorphisms: for faithful normal states $\phi$, $\psi$ on $\cstar{M}$ and $\alpha \in \Aut(\cstar{M})$, we have
\beq \label{eq:cocyclecovariance}
\alpha\bigl( \Delta^{it}_{\phi \alpha|\psi \alpha} \Delta^{-it}_{\psi \alpha} \bigr) = \bigl( \Delta^{it}_{\phi|\psi} \Delta^{-it}_{\psi} \bigr), \qquad t \in \RR .
\eeq

\subsection{Definition of the index}

Let $\ql{A}$ be a quasi-local algebra over $\ZZ$. A state $\omega$ on $\ql{A}$ defines a GNS representation $\pi_{\omega}: \ql{A} \to B(\hilb{H})$ on a Hilbert space $\hilb{H} = \hilb{H}_{\omega}$ with a cyclic vector $\Omega$ satisfying $\omega(x) = \lal \Omega, \pi_{\omega}(x) \Omega\ral$. We have an associated von Neumann algebra $\cstar{M} = \pi_{\omega}(\ql{A})''$ and a net of von Neumann subalgebras
\beq
\cstar{M}_U = \Big( \bigcup_{V \subset U} \pi_{\omega}(\ql{A}_V) \Big)'' \subset \cstar{M}, \qquad U \subset \ZZ,
\eeq
where the union is over bounded subsets of $U$.

We will need the following condition on the state that basically formalizes the idea that the state is sufficiently generic and has short-range correlations (e.g. a thermal state):
\begin{definition} \label{def:admissible}
We say that a locally normal state $\omega$ is {\it admissible} if $\cstar{M}$ is a factor, $\Omega$ is separating for $\cstar{M}$, and if there exist $r > 0$ and a unit vector $\Psi \in \hilb{H}$ such that there are no correlations between $\cstar{M}_{(-\infty,-r]}$ and $\cstar{M}_{[r,\infty)}$ in the state defined by $\Psi$:
\beq \label{eq:nocorrelations}
\lal \Psi, a b \Psi \ral = \lal \Psi, a \Psi\ral \lal \Psi, b \Psi\ral, \text{ for any $a \in \cstar{M}_{(-\infty,-r]}$ and $b \in \cstar{M}_{[r,\infty)}$}.
\eeq
\end{definition}
\noindent
It is easy to see that such a state exists for any invertible quasi-local algebra. Indeed, it can be constructed by choosing a faithful product state on $\Mat(\ZZ)$ and a bounded spread isomorphism $\iota: \ql{A} \otimes \tilde{\ql{A}} \to \Mat(\ZZ)$ for some inverse quasi-local algebra $\tilde{\ql{A}}$:
\beq
\omega(a) = \varphi(\iota(a \otimes 1)), \qquad \varphi = \bigotimes_{j \in \ZZ} \varphi_j ,
\eeq
where $\varphi_j$ are faithful normal states on the sites of $\Mat(\ZZ)$. If $\iota$ has spread $\ell$, then we can choose $r > \ell$, and Eq.~(\ref{eq:nocorrelations}) holds for $\Psi = \Omega$.

Let $\omega$ be an admissible state on a stable invertible quasi-local algebra $\ql{A}$. Our first observation is that the modular flow $\sigma^{(\omega)}_t$ on $\cstar{M}$ associated with the state $\omega$ admits a factorization into an automorphism acting on the left half-line, an automorphism acting on the right half-line and an inner automorphism of $\cstar{M}$:

\begin{prop}
\label{prop:ModularFlowFactorization}
For $r$ large enough, the modular flow automorphism $\sigma^{(\omega)}_t$ for $\cstar{M}$ admits a factorization
\beq
\label{eq:modularflowfactorization}
\sigma^{(\omega)}_t = \Ad_{u_t}\,  \alpha_t \,\beta_t , \qquad t \in \RR,
\eeq
where $\alpha_t$, $\beta_t \in \Aut(\cstar{M})$ are automorphisms acting trivially on $\cstar{M}_{>-r}$ and $\cstar{M}_{<r}$, respectively, and $u_t \in \cstar{M}$ is a unitary. For any such factorization, we have
\beq \label{eq:alphabetacommute}
\alpha_t \, \beta_s = \beta_s \, \alpha_t, \qquad s,t \in \RR .
\eeq
\end{prop}
\noindent
Note that no continuity in $t$ for $\alpha_t$, $\beta_t$, $u_t$ is assumed a priori. We show in Proposition \ref{prop:flows} that $\alpha_t$ and $\beta_t$ can actually be chosen to be flows, i.e. continuous one-parameter groups of automorphisms.

Given a factorization as in Eq.~(\ref{eq:modularflowfactorization}) and Eq. (\ref{eq:flowcovariance}), we have
\beq \label{eq:alphacommutator}
\beta_{t_1} \beta_{t_2} = \Ad_{v(t_1,t_2)} \beta_{t_2} \beta_{t_1},
\eeq
where $v(t_1,t_2) \in \cstar{M}$ is a unitary defined by
\beq \label{eq:vdef}
v(t_1,t_2) = \beta_{t_1}(u^{-1}_{t_2}) \, \bigl( \Delta^{it_2}_{\psi_{t_1}|\omega} \Delta_{\omega}^{-it_2} \bigr) \, u_{t_2}, \qquad \psi_t = \omega \beta^{-1}_t .
\eeq
At equal times, the unitary $v(t,t)$ is a phase factor. It turns out to be a continuous function of $t$:
\begin{prop}
We have
\beq
v(t,t) = \beta_{t}(u^{-1}_{t}) \, \bigl( \Delta^{it}_{\omega \beta^{-1}_{t}|\omega} \Delta_{\omega}^{-it} \bigr) \, u_{t} = e^{2 \pi i \frac{c_-(\ql{A})}{24} t^2}, \qquad t \in \RR,
\eeq
for a real number $c_-(\ql{A}) \in \RR$.
\label{prop:continuityofV}
\end{prop}
\noindent
We can express $c_-(\ql{A})$ more explicitly if we use a factorization with $\alpha_t$, $\beta_t$ being flows.
\begin{prop} \label{prop:continuation}
Consider a factorization Eq.~(\ref{eq:modularflowfactorization}) with $\alpha_t$ and $\beta_t$ being flows (see Proposition \ref{prop:flows}). For any $t \in \RR$, the function
\beq \label{eq:Fdef}
F_t(s) = \omega \bigl( u_s \, \beta_t(u^{-1}_s) \bigr), \qquad s \in \RR,
\eeq
admits an analytic continuation to the strip $0 < \Im s < 1$ which is continuous on the closure of the strip and
\beq \label{eq:Fvalue}
c_-(\ql{A}) =  - \frac{12}{\pi} \frac{\log F_t(i)}{t}, \qquad t \neq 0.
\eeq
\end{prop}

\begin{remark} \label{rem:current}
Let's pretend that our algebra of observables is finite-dimensional with $\cstar{M} = B(\hilb{H}) \otimes 1$ acting on $\hilb{H} \otimes \hilb{H}^*$, $\Omega = \rho^{1/2}$, and that the entanglement Hamiltonian $K = -\log \rho$ can be decomposed as $K_L + K_0 + K_R$, where $K_L$ and $K_R$ are supported on $(-\infty,-r]$ and $[r,\infty)$, respectively, and $K_0$ is supported near $(-r,r)$. Then $\Delta^{it}_{\omega}$ corresponds to $e^{-it(K \otimes 1 - 1 \otimes K)}$ and we can choose $\alpha_t$ to be a conjugation with $e^{-it(K_L \otimes 1 - 1 \otimes K_L)}$, $\beta_t$ to be a conjugation with $e^{-it (K_R \otimes 1 - 1 \otimes K_R)}$, and
\beq
u_t = \bigl( e^{-itK} \, e^{itK_L} \, e^{itK_R} \bigr) \otimes 1 .
\eeq
By a simple computation in the limit $t \to 0$, we see that $v(t,t) = e^{i J^K t^2 + O(t^3)}$,
where
\beq
J^K = i \Tr(\rho \, [K_L + K_0, K_R])
\eeq
is the current of the entanglement Hamiltonian from the left half-line to the right half-line. Assuming $v(t,t) = e^{2 \pi i \frac{c_-}{24} t^2}$, we get
\beq
J^K = \frac{\pi}{12} c_- .
\eeq
Of course, this computation is formal, $c_-$ actually vanishes for finite-dimensional algebras. However, it gives a flavor of why $v(t,t)$ is related to the entanglement energy current.
\end{remark}

\begin{theorem} \label{thm:cDef}
The real number $c_-(\ql{A})$ defined above does not depend on the choices of the admissible state $\omega$ and of the factorization in Eq.~(\ref{eq:modularflowfactorization}). It is an invariant of the Brauer class of the quasi-local algebra and defines a homomorphism $\Brgr(\ZZ) \to \RR$. In particular, if $c_-(\ql{A}) \neq 0$, then $\ql{A}$ is not bounded spread isomorphic to $\Mat(\ZZ)$, i.e. $\ql{A}$ does not admit a lattice realization.
\end{theorem}

\begin{definition} \label{def:cminus}
Let $\ql{A}$ be a stable invertible quasi-local algebra over $\ZZ$. Let $\omega$ be an admissible state on $\ql{A}$ with the modular flow $\sigma^{(\omega)}_t$ on $\cstar{M} = \pi_{\omega}(\ql{A})''$, and let $\sigma^{(\omega)}_t = \Ad_{u_t} \alpha_t \beta_t$ be its factorization for $r$ large enough, where $\alpha_t$, $\beta_t \in \Aut(\cstar{M})$ act trivially on $\cstar{M}_{>-r}$ and $\cstar{M}_{<r}$, respectively, and $u_t \in \cstar{M}$. The {\it chiral central charge} of $\ql{A}$ is the real number $c_-(\ql{A})$ uniquely determined by
\beq
\beta_{t}(u^{-1}_{t}) \, \bigl( \Delta^{it}_{\omega \beta^{-1}_{t}|\omega} \Delta_{\omega}^{-it} \bigr) \, u_{t} = e^{2 \pi i \frac{c_-(\ql{A})}{24} t^2}, \qquad t \in \RR.
\eeq
By Theorem \ref{thm:cDef}, $c_-(\ql{A})$ does not depend on the choice of $\omega$ and of the factorization. For any invertible quasi-local algebra $\ql{A}$ over $\ZZ$, we set $c_-(\ql{A}) = c_-(\ql{A} \otimes \Mat(\ZZ))$. For an invertible quasi-local algebra $\ql{A}$ over $\RR$, we set $c_-(\ql{A}) = c_-(\ql{A}^{\text{dis.}})$.
\end{definition}

\noindent
In Section \ref{sec:nets}, we show that $c_-(\ql{A})$ coincides with the central charge for quasi-local algebras of holomorphic conformal nets, showing that their algebras are not bounded spread isomorphic to $\Mat(\ZZ)$.

\section{Proofs} \label{sec:proofs}

\subsection{Factorization of the modular flow}

We use invertibility of quasi-local algebras to show factorization of the modular flow $\sigma^{(\omega)}_t$ for an admissible state $\omega$. We say that an automorphism $\alpha$ of $\cstar{M}$ is {\it split} if for large enough $r$, we have $\alpha = \Ad_u \alpha_L \alpha_R$, where $\alpha_L$, $\alpha_R \in \Aut(\cstar{M})$ are automorphisms acting trivially on $\cstar{M}_{>-r}$ and $\cstar{M}_{<r}$, respectively, and $u \in \cstar{M}$.

\begin{lemma} \label{lma:split}
Let $\ql{A}$ be a stable invertible quasi-local algebra with an admissible state $\omega$, and let $\alpha$ be an automorphism of $\cstar{M} = \pi_{\omega}(\ql{A})''$. Suppose that there is an inverse $\tilde{\ql{A}}$ of $\ql{A}$ with an admissible state $\tilde{\omega}$ and an automorphism $\tilde{\alpha}$ of $\tilde{\cstar{M}} = \pi_{\tilde{\omega}}(\tilde{\ql{A}})''$ such that the automorphism $\alpha \otimes \tilde{\alpha}$ of the von Neumann algebra $\cstar{M} \otimes \tilde{\cstar{M}}$ of $\ql{A} \otimes \tilde{\ql{A}}$ is split. Then $\alpha$ is split.
\end{lemma}

\begin{proof}
Without loss of generality, we can assume that $\tilde{\ql{A}}$ is stable. We have a bounded spread isomorphism $\iota: \ql{A} \otimes \tilde{\ql{A}} \to \Mat(\ZZ)$ of spread $\ell$ and a state $\psi = (\omega \otimes \tilde{\omega}) \iota^{-1}$ on $\Mat(\ZZ)$.

The von Neumann algebra of $\Mat(\ZZ)$ in the GNS representation of $\psi$ is $\cstar{N} = \cstar{M} \otimes \tilde{\cstar{M}}$. Let $\cstar{N}_{<n}$ and $\cstar{N}_{\geq n}$ be its subalgebras generated by the sites in $(-\infty,n)$ and $[n,\infty)$. Since $\iota$ has spread $\ell$, we have
\beq \label{eq:Nspread}
\cstar{M}_{<n-\ell} \otimes \tilde{\cstar{M}}_{<n-\ell} \subset \cstar{N}_{<n} \subset \cstar{M}_{<n+\ell} \otimes \tilde{\cstar{M}}_{<n+\ell}, \qquad \cstar{M}_{\geq n+\ell} \otimes \tilde{\cstar{M}}_{\geq n+\ell} \subset \cstar{N}_{\geq n} \subset \cstar{M}_{\geq n-\ell} \otimes \tilde{\cstar{M}}_{\geq n-\ell}.
\eeq
Let $\Psi \in \hilb{H}$ and $\tilde{\Psi} \in \tilde{\hilb{H}}$ be the unit vectors from Definition \ref{def:admissible} for $\omega$ and $\tilde{\omega}$, respectively, where $\tilde{\hilb{H}}$ is the Hilbert space of $\pi_{\tilde{\omega}}$ with the cyclic vector $\tilde{\Omega}$. By Eq.~(\ref{eq:Nspread}), the vector $\Psi \otimes \tilde{\Psi}$ defines a state on $\cstar{N}$ without correlations between $\cstar{N}_{<-m}$ and $\cstar{N}_{\geq m}$ for $m$ large enough. Since $\cstar{N}$ is a factor and the sites in $[-m,m)$ generate a type I factor, we have
\beq \label{eq:Nsplit}
\cstar{N} = \cstar{N}_{<0} \otimes \cstar{N}_{\geq 0},
\eeq
where $\cstar{N}_{<0}$ and $\cstar{N}_{\geq 0}$ are properly infinite factors. We say that an automorphism of $\cstar{N}$ {\it splits at $0$} if it is equal to $\Ad_w (\eta_{<0} \otimes \eta_{\geq 0})$ for a unitary $w \in \cstar{N}$ and $\eta_{<0} \in \Aut(\cstar{N}_{<0})$, $\eta_{\geq 0} \in \Aut(\cstar{N}_{\geq 0})$. By Eqs.~(\ref{eq:Nspread}) and (\ref{eq:Nsplit}), $\alpha \otimes \tilde{\alpha}$ splits at $0$.

Let $\rho$ be the automorphism of $\Mat(\ZZ) \otimes \Mat(\ZZ) = (\ql{A} \otimes \tilde{\ql{A}}) \otimes (\ql{A} \otimes \tilde{\ql{A}})$ which exchanges the two copies of $\ql{A}$. By \cite[Proposition~4.17]{JST}, it is a quantum circuit. It splits at $0$ with respect to $\cstar{N} \otimes \cstar{N} = (\cstar{N}_{<0} \otimes \cstar{N}_{<0}) \otimes (\cstar{N}_{\geq 0} \otimes \cstar{N}_{\geq 0})$, since the gates acting across the cut form a single unitary. Conjugating $(\alpha \otimes \tilde{\alpha}) \otimes \Id_{\cstar{N}}$ by $\rho$, we see that
\beq
(\Id_{\cstar{M}} \otimes \tilde{\alpha}) \otimes (\alpha \otimes \Id_{\tilde{\cstar{M}}})
\eeq
splits at $0$ as well. Let $J$ be the modular conjugation for $(\cstar{N}, \Omega \otimes \tilde{\Omega})$. The factor generated by $\cstar{N}_{\geq 0}$ and $J \cstar{N}_{\geq 0} J$ is of type I. Hence, the same is true for the factor generated by the image of $\cstar{N}_{\geq 0} \otimes \cstar{N}_{\geq 0}$ under the automorphism above and $J \cstar{N}_{\geq 0} J \otimes J \cstar{N}_{\geq 0} J$. Therefore, the same is true for the factor generated by $(\alpha \otimes \Id)(\cstar{N}_{\geq 0})$ and $J \cstar{N}_{\geq 0} J$. Its commutant is generated by $(\alpha \otimes \Id)(\cstar{N}_{<0})$ and $J \cstar{N}_{<0} J$. Thus, the Hilbert space $\hilb{H} \otimes \tilde{\hilb{H}}$ factorizes in two ways: the factors $J \cstar{N}_{<0} J$ and $J \cstar{N}_{\geq 0} J$ act on the two tensor factors with the commutants $\cstar{N}_{<0}$ and $\cstar{N}_{\geq 0}$ in the first case, and with the commutants $(\alpha \otimes \Id)(\cstar{N}_{<0})$ and $(\alpha \otimes \Id)(\cstar{N}_{\geq 0})$ in the second case. Since $\cstar{N}_{<0}$ and $\cstar{N}_{\geq 0}$ are properly infinite, in both cases $J \cstar{N}_{<0} J$ and $J \cstar{N}_{\geq 0} J$ are in standard form. By the uniqueness of the standard form, the two factorizations are related by a unitary $w$ which commutes with $J \cstar{N} J$, i.e. $w \in \cstar{N}$. Then $\Ad_w$ maps $\cstar{N}_{<0}$ and $\cstar{N}_{\geq 0}$ to their images under $\alpha \otimes \Id$, and therefore $\alpha \otimes \Id$ splits at $0$:
\beq \label{eq:sigmasplit}
\alpha \otimes \Id = \Ad_{w} (\eta_{<0} \otimes \eta_{\geq 0}).
\eeq
Let $r > \ell$. Changing $\eta_{\geq 0}$ by an inner automorphism, we can assume that $\Id \otimes \eta_{\geq 0}$ is trivial on $\cstar{N}_{<r+\ell} \supset \cstar{M}_{<r} \otimes \tilde{\cstar{M}}_{<r}$ since all infinite projections in the factor $\cstar{N}_{\geq 0}$ are equivalent (see the proof of \cite[Lemma 2.1]{sopenko2025reflection}). Similarly, we can assume that $\eta_{<0} \otimes \Id$ is trivial on $\cstar{M}_{>-r} \otimes \tilde{\cstar{M}}_{>-r}$.

It remains to make these automorphisms trivial on $\tilde{\cstar{M}}$. We first show that $\Id \otimes \eta_{\geq 0}$ acts on $\cstar{M}_{<r} \otimes \tilde{\cstar{M}}$ as a conjugation with a unitary from $\cstar{N}$. Consider the automorphism $(\alpha \otimes \Id) \otimes \Id_{\cstar{N}}$ of $\cstar{N} \otimes \cstar{N} = (\cstar{M} \otimes \tilde{\cstar{M}}) \otimes (\cstar{M} \otimes \tilde{\cstar{M}})$. It acts only on the first copy of $\cstar{M}$. Therefore, we can factorize it as in Eq.~(\ref{eq:sigmasplit}) using either the first or the second copy of $\tilde{\cstar{M}}$. We denote the corresponding automorphisms by $\eta_{<0}$, $\eta_{\geq 0}$ in the first case and by $\eta'_{<0}$, $\eta'_{\geq 0}$ in the second case. By Eq.~(\ref{eq:Nspread}), both factorizations are with respect to the same tensor product $(\cstar{N}_{<0} \otimes \cstar{N}_{<0}) \otimes (\cstar{N}_{\geq 0} \otimes \cstar{N}_{\geq 0})$. Hence, $\Id \otimes \eta_{\geq 0}$ and $\Id \otimes \eta'_{\geq 0}$ coincide up to a conjugation with a unitary from $\cstar{N} \otimes \cstar{N}$ \cite[Corollary~1.14]{Kallman1969}. By construction, $\Id \otimes \eta'_{\geq 0}$ is trivial on $\cstar{M}_{<r}$ and on the first copy of $\tilde{\cstar{M}}$. Thus, $\Id \otimes \eta_{\geq 0}$ acts on $\cstar{M}_{<r} \otimes \tilde{\cstar{M}}$ as a conjugation with a unitary from $\cstar{N} \otimes \cstar{N}$. Since $\ql{A}$ is stable, the relative commutant of $\cstar{M}_{<r} \otimes \tilde{\cstar{M}}$ in $\cstar{N}$ is properly infinite, and this unitary can be chosen from $\cstar{N}$ \cite[Vol.~II, Corollary~6.3.5]{KadisonRingrose1986}. Composing $\Id \otimes \eta_{\geq 0}$ with the inverse of this conjugation, we get an automorphism of $\cstar{N}$ which is trivial on $\cstar{M}_{<r} \otimes \tilde{\cstar{M}}$. Therefore, it is equal to $\alpha_R \otimes \Id$ for some $\alpha_R \in \Aut(\cstar{M})$ trivial on $\cstar{M}_{<r}$. Similarly, up to an inner automorphism, $\eta_{<0} \otimes \Id$ is equal to $\alpha_L \otimes \Id$ for some $\alpha_L \in \Aut(\cstar{M})$ trivial on $\cstar{M}_{>-r}$. By Eq.~(\ref{eq:sigmasplit}), we have $\alpha \otimes \Id = \Ad_{u} (\alpha_L \alpha_R \otimes \Id)$ for a unitary $u \in \cstar{N}$. Since both sides are trivial on $\tilde{\cstar{M}}$, the unitary $u$ commutes with $\tilde{\cstar{M}}$. Hence, $u \in \cstar{M}$ and $\alpha = \Ad_u \alpha_L \alpha_R$.
\end{proof}

\begin{proof}[Proof of Proposition \ref{prop:ModularFlowFactorization}]
Let $\tilde{\ql{A}}$ be a stable inverse quasi-local algebra for $\ql{A}$ with an admissible state $\tilde{\omega}$ and $\tilde{\cstar{M}} = \pi_{\tilde{\omega}}(\tilde{\ql{A}})''$. We use the notation of the proof of Lemma \ref{lma:split}. As in Eq.~(\ref{eq:Nsplit}), for $n > 0$ we have $\cstar{N} = \cstar{N}_{<-n} \otimes \cstar{N}_{[-n,n)} \otimes \cstar{N}_{\geq n}$, where $\cstar{N}_{[-n,n)}$ is the type I factor generated by the sites in $[-n,n)$. The modular flow $\sigma^{(\omega)}_t \otimes \sigma^{(\tilde{\omega})}_t$ of $\omega \otimes \tilde{\omega}$ differs from the modular flow of a product of faithful normal states on these three factors by conjugation with the Connes cocycle. Therefore, $\sigma^{(\omega)}_t \otimes \sigma^{(\tilde{\omega})}_t$ is split, and by Lemma \ref{lma:split}, $\sigma^{(\omega)}_t$ is split as well.

Let now Eq.~(\ref{eq:modularflowfactorization}) be any factorization with $r > \ell$. By Eq.~(\ref{eq:Nspread}), $\beta_t \otimes \Id$ is trivial on $\cstar{N}_{<0}$ and $\alpha_s \otimes \Id$ is trivial on $\cstar{N}_{\geq 0}$. By Eq.~(\ref{eq:Nsplit}), they act on different tensor factors of $\cstar{N}$ and therefore commute.
\end{proof}

\subsection{Continuity of the phase factor} \label{sec:continuity}

By definition, $v(t_1,t_2)$ and $v(t_2,t_1)$ implement automorphisms which are inverses of each other. We introduce phase factors
\beq
w(t_1,t_2) = v(t_1,t_2) v(t_2,t_1),
\eeq
which satisfy $w(t_1,t_2) = w(t_2,t_1)$.

\begin{lemma} \label{lma:independence}
Both $w(t_1,t_2)$ and $v(t,t)$ do not depend on the choice of the factorization in Eq.~(\ref{eq:modularflowfactorization}).
\end{lemma}
\begin{proof}
Let $\sigma^{(\omega)}_t = \Ad_{\hat{u}_t} \hat{\alpha}_t \hat{\beta}_t$ be another factorization as in Eq.~(\ref{eq:modularflowfactorization}), and let $\hat{v}(t_1,t_2)$ be the corresponding unitaries in Eq.~(\ref{eq:vdef}). We use the notation of the proof of Proposition \ref{prop:ModularFlowFactorization} and assume $r > \ell$ for both factorizations. Then $\beta_t \otimes \Id$ and $\hat{\beta}_t \otimes \Id$ act only on $\cstar{N}_{\geq 0}$, while $\alpha_t \otimes \Id$ and $\hat{\alpha}_t \otimes \Id$ act only on $\cstar{N}_{<0}$. Since $\cstar{N}_{<0}$ and $\cstar{N}_{\geq 0}$ are factors, the equality of the two factorizations implies that these automorphisms coincide up to conjugations with unitaries in $\cstar{N}_{\geq 0}$ and $\cstar{N}_{<0}$, respectively \cite[Corollary~1.14]{Kallman1969}. These unitaries commute with $\tilde{\cstar{M}}$, and we get
\beq
\hat{\alpha}_t = \Ad_{a_t} \alpha_t, \qquad \hat{\beta}_t = \Ad_{b_t} \beta_t, \qquad \hat{u}_t = \lambda_t \, u_t \, a_t^* \, b_t^*
\eeq
for unitaries $a_t, b_t \in \cstar{M}$ with $a_t \in \cstar{N}_{<0}$, $b_t \in \cstar{N}_{\geq 0}$, and $\lambda_t \in U(1)$.

Let $\psi_{t_1} = \omega \beta^{-1}_{t_1}$ and $\hat{\psi}_{t_1} = \omega \hat{\beta}^{-1}_{t_1}$. If $\psi_{t_1}$ is defined by a vector $\Psi$, then $\hat{\psi}_{t_1}$ is defined by the vector $\hat{\Psi} = b_{t_1} \Psi$, and $\Delta^{is}_{\hat{\psi}_{t_1}|\omega} = b_{t_1} \Delta^{is}_{\psi_{t_1}|\omega} \, b_{t_1}^*$. Substituting it into Eq.~(\ref{eq:vdef}) and using $\sigma^{(\omega)}_{t_2}(b_{t_1}^*) \, u_{t_2} = u_{t_2} \, \beta_{t_2}(b_{t_1}^*)$, we get
\beq
\hat{v}(t_1,t_2) = b_{t_1} \beta_{t_1}(b_{t_2}) \, v(t_1,t_2) \, \bigl( b_{t_2} \beta_{t_2}(b_{t_1}) \bigr)^* .
\eeq
Since $v(t,t)$ and $w(t_1,t_2)$ are phases, it implies $\hat{v}(t,t) = v(t,t)$ and $\hat{v}(t_1,t_2) \hat{v}(t_2,t_1) = w(t_1,t_2)$.
\end{proof}

We now prove continuity of $v(t,t)$.

\begin{proof}[Proof of Proposition \ref{prop:continuityofV}]
The unitary $u_{t_1} \alpha_{t_1} \beta_{t_1}(u_{t_2})$ and the automorphisms $\alpha_{t_1} \alpha_{t_2}$, $\beta_{t_1} \beta_{t_2}$ give a factorization of $\sigma^{(\omega)}_{t_1+t_2}$. 
Let $\psi_{t_1} = \omega \beta^{-1}_{t_1}$, $\psi_{t_2} = \omega \beta^{-1}_{t_2}$ and $\psi_{12} = \omega \beta^{-1}_{t_2} \beta^{-1}_{t_1}$. The chain rule in Eq.~(\ref{eq:chainrule}) for the states $\phi = \psi_{12}$, $\psi = \psi_{t_1}$ and $\omega$ gives
\beq \label{eq:chainrulepsi}
\bigl( \Delta^{is}_{\psi_{12}|\omega} \Delta^{-is}_{\omega} \bigr) = \bigl( \Delta^{is}_{\psi_{12}|\psi_{t_1}} \Delta^{-is}_{\psi_{t_1}} \bigr) \, \bigl( \Delta^{is}_{\psi_{t_1}|\omega} \Delta^{-is}_{\omega} \bigr) .
\eeq
Applying Eq.~(\ref{eq:cocyclecovariance}) to the first factor with $\phi = \psi_{t_2}$, $\psi = \omega$ and $\alpha = \beta^{-1}_{t_1}$, we get
\beq
\bigl( \Delta^{is}_{\psi_{12}|\omega} \Delta^{-is}_{\omega} \bigr) = \beta_{t_1} \bigl( \Delta^{is}_{\psi_{t_2}|\omega} \Delta^{-is}_{\omega} \bigr) \, \bigl( \Delta^{is}_{\psi_{t_1}|\omega} \Delta^{-is}_{\omega} \bigr) .
\eeq
Using Eqs.~(\ref{eq:alphacommutator}), (\ref{eq:vdef}) and $\alpha_{t_1}(v(t_3,t_2)) = v(t_3,t_2)$, we get
\beq \label{eq:vcocycle}
v(t_1+t_2,t_3) = \beta_{t_1}(v(t_2,t_3)) v(t_1,t_3), \,\,\,\,\,\, v(t_3,t_1 + t_2) = v(t_3,t_1)  \beta_{t_1}(v(t_3,t_2)),
\eeq
which implies
\beq
w(t_1 + t_2, t_3) = w(t_1, t_3) w(t_2, t_3).
\eeq
It follows that $w(t_1,t_2)$ is a symmetric bicharacter of $\RR$, i.e. a symmetric function $\RR \times \RR \to U(1)$ which is a homomorphism in each argument.

We now prove that $w(s,t) \to 1$ as $s \to 0$ for fixed $t$, which implies $w(t_1,t_2) = e^{2 \pi i \lambda t_1 t_2}$ for some $\lambda \in \RR$.\footnote{The argument for continuity from this paragraph is due to ChatGPT Astra 6.3.} We will use that closed subgroups and finite products of Polish groups are Polish. It is well known that the group $U(\hilb{H})$ of unitary operators on a separable Hilbert space with the strong topology is Polish. The group $U(\cstar{M})$ of unitary elements of $\cstar{M}$ is a closed subgroup of $U(\hilb{H})$. The group $\Aut(\cstar{M})$ with the natural\footnote{Haagerup's $u$-topology, i.e. the topology of pointwise norm convergence on $\cstar{M}_*$} topology is also isomorphic to a closed subgroup of $U(\hilb{H})$ \cite{Haagerup1975}. Therefore, both groups are Polish. Let $G_L$ and $G_R$ be the closed subgroups of $\Aut(\cstar{M})$ of automorphisms acting trivially on $\cstar{M}_{>-r}$ and $\cstar{M}_{<r}$, respectively. By the last paragraph of the proof of Proposition \ref{prop:ModularFlowFactorization}, the elements of $G_L$ commute with the elements of $G_R$. Hence, $(u,\alpha,\beta) \mapsto \Ad_u \alpha \beta$ is a continuous homomorphism from the Polish group $U(\cstar{M}) \rtimes (G_L \times G_R)$ to $\Aut(\cstar{M})$. The subgroup $H$ of elements $(s,u,\alpha,\beta) \in \RR \times (U(\cstar{M}) \rtimes (G_L \times G_R))$ with $\sigma^{(\omega)}_s = \Ad_u \alpha \beta$ is a closed subgroup of a Polish group, and therefore is also Polish. By Proposition \ref{prop:ModularFlowFactorization}, we have a continuous surjective homomorphism $H \to \RR$ of Polish groups. Since a continuous surjective homomorphism of Polish groups is open \cite[Sect.~1.2]{BeckerKechris1996}, for any sequence $s_j \to 0$ we can choose factorizations with $u_{s_j} \to 1$, $\alpha_{s_j} \to \Id$ and $\beta_{s_j} \to \Id$, and hence $v(t,s_j) \to 1$ strongly. Let $\psi_{s_j} = \omega \beta^{-1}_{s_j}$, and let $\Psi_j$ be the vector in the natural cone of $(\cstar{M},\Omega)$ that defines $\psi_{s_j}$. Then $S_{\psi_{s_j}|\omega} = J \Delta^{1/2}_{\psi_{s_j}|\omega}$, where $J$ is the modular conjugation for $(\cstar{M},\Omega)$, and $\|\Psi_j - \Omega\|^2 \leq \|\psi_{s_j} - \omega\| \to 0$. Hence, $\|(\Delta^{1/2}_{\psi_{s_j}|\omega} - 1)\Omega\| = \|\Psi_j - \Omega\| \to 0$, which implies $\Delta^{it}_{\psi_{s_j}|\omega} \Omega \to \Omega$. Since $\bigl( \Delta^{it}_{\psi_{s_j}|\omega} \Delta^{-it}_{\omega} \bigr) \in \cstar{M}$ and $\Omega$ is cyclic for $\cstar{M}'$, we get $\bigl( \Delta^{it}_{\psi_{s_j}|\omega} \Delta^{-it}_{\omega} \bigr) \to 1$ strongly, and therefore $v(s_j,t) \to 1$ strongly. By Lemma \ref{lma:independence}, we have $w(s_j,t) \to 1$.

Since $w(t_1,t_2) = e^{2 \pi i \lambda t_1 t_2}$ for some $\lambda \in \RR$, by Eq.~(\ref{eq:vcocycle}) we have $v(t,2t) = v(t,t)^2$ and
\beq
v(2t,2t) = \beta_t (v(t,2t)) v(t,2t) = v(t,t)^4 = w(t,t)^2 = e^{4 \pi i \lambda t^2}.
\eeq
Since $t$ is arbitrary, it implies $v(t,t) = e^{\pi i \lambda t^2} = e^{2 \pi i \frac{c_-}{24} t^2}$ for $\lambda = c_{-}/12$.
\end{proof}

\begin{prop} \label{prop:flows}
Let $\ql{A}$ be a stable invertible quasi-local algebra with an admissible state $\omega$. For $r$ large enough, the factorization in Eq.~(\ref{eq:modularflowfactorization}) can be chosen such that $\alpha_t$ and $\beta_t$ are flows.
\end{prop}
\begin{proof}
The homomorphism $H \to \RR$ from the proof of Proposition \ref{prop:continuityofV} has a Borel section \cite[Theorems~12.17 and~15.1]{Kechris1995}. Hence, we can choose $u_t$, $\alpha_t$, $\beta_t$ to be Borel functions of $t$. Since $\ql{A}$ is stable, there are isometries $s_i \in \cstar{M}_{\geq r}$, $i \in \NN$, with $s_i^* s_j = \delta_{ij}$ and $\sum_i s_i s_i^* = 1$. Changing $\beta_t$ by a conjugation with the unitary $\sum_i s_i \beta_t(s_i)^*$, which commutes with $\cstar{M}_{<r}$, we can assume that $\beta_t$ is trivial on the type I factor generated by $s_i s_j^*$. We identify this factor with $B(L^2(\RR))$ and use the corresponding factorization $\hilb{H} = \hilb{H}_0 \otimes L^2(\RR)$.

As in the proof of Lemma \ref{lma:independence}, since $\alpha_{t_1} \alpha_{t_2}$ and $\beta_{t_1} \beta_{t_2}$ give a factorization of $\sigma^{(\omega)}_{t_1+t_2}$, we have
\beq
\beta_{t_1} \beta_{t_2} = \Ad_{b(t_1,t_2)} \, \beta_{t_1+t_2}
\eeq
for unitaries $b(t_1,t_2) \in \cstar{M}$ which are Borel functions of $t_1$, $t_2$ and commute with $\cstar{M}_{<r}$ and $B(L^2(\RR))$. By associativity, $\beta_{t_1}(b(t_2,t_3)) \, b(t_1,t_2+t_3)$ and $b(t_1,t_2) \, b(t_1+t_2,t_3)$ differ by a phase, which is a 3-cocycle of $\RR$ with values in $U(1)$. Since the cohomology $H^3(\RR,U(1))$ defined by Borel cochains vanishes \cite[Corollary~4.2.3, Theorem~4.2.5 and Corollary~4.2.7]{MathaiRosenberg2005}, we can choose the phases of $b(t_1,t_2)$ so that
\beq \label{eq:pcocycle}
\beta_{t_1}(b(t_2,t_3)) \, b(t_1,t_2+t_3) = b(t_1,t_2) \, b(t_1+t_2,t_3) .
\eeq
Let $b_t \in \cstar{M}$ be the unitary defined by $(b_t \xi)(x) = b(t,x-t)^* \, \xi(x-t)$, where we view vectors $\xi \in \hilb{H}$ as functions of $x \in \RR$ valued in $\hilb{H}_0$, and $b(t_1,t_2)$ acts on $\hilb{H}_0$, since it commutes with $B(L^2(\RR))$. By Eq.~(\ref{eq:pcocycle}), we have
\beq
b_{t_1} \, \beta_{t_1}(b_{t_2}) \, b(t_1,t_2) = b_{t_1+t_2} ,
\eeq
and therefore $\Ad_{b_t} \beta_t$ is a one-parameter group of automorphisms. It is trivial on $\cstar{M}_{<r}$, and it is continuous since it is Borel \cite[Theorem~9.10]{Kechris1995}. Similarly, we can change $\alpha_t$ by inner automorphisms so that it becomes a flow trivial on $\cstar{M}_{>-r}$. These inner automorphisms can be absorbed into $u_t$.
\end{proof}

\begin{proof}[Proof of Proposition \ref{prop:continuation}]
Since $\alpha_t, \beta_t$ are flows, $v(t,s)$ is a phase factor defining a continuous homomorphism in each argument. By Proposition \ref{prop:continuityofV},
\beq
v(t,s) = e^{2 \pi i \frac{c_-(\ql{A})}{24} t s}, \qquad t,s \in \RR.
\eeq
Let $\psi_t = \omega \beta^{-1}_t$. We have $u_s \, \beta_t(u^{-1}_s) = v(t,s) \bigl( \Delta^{is}_{\psi_t|\omega} \Delta^{-is}_{\omega} \bigr)^*$, and since $\Delta_{\omega} \Omega = \Omega$, we get
\beq
F_t(s) = e^{2 \pi i \frac{c_-(\ql{A})}{24} t s} \, \lal \Omega, \Delta^{-is}_{\psi_t|\omega} \Omega \ral .
\eeq
The vector $\Omega$ is in the domain of $\Delta^{1/2}_{\psi_t|\omega}$. Therefore, the right-hand side is analytic for $0 < \Im s < 1$ and continuous for $0 \leq \Im s \leq 1$. If $\psi_t$ is defined by a vector $\Psi$, then at $s = i$ we have $\lal \Omega, \Delta_{\psi_t|\omega} \Omega \ral = \| S_{\psi_t|\omega} \Omega \|^2 = \| \Psi \|^2 = 1$, which implies Eq.~(\ref{eq:Fvalue}).
\end{proof}

\subsection{Independence of the choices}

\begin{proof}[Proof of Theorem \ref{thm:cDef}]
For an admissible state $\omega$ on $\ql{A}$, we denote by $c_-(\omega)$ the number defined by Proposition \ref{prop:continuityofV}. By Lemma \ref{lma:independence}, it does not depend on the choice of the factorization in Eq.~(\ref{eq:modularflowfactorization}).

Firstly, we note that for stable invertible quasi-local algebras $\ql{A}$, $\ql{A}'$ with admissible states $\omega$, $\omega'$, we have $c_-(\omega \otimes \omega') = c_-(\omega) + c_-(\omega')$. Secondly, if $\iota: \ql{A} \to \ql{A}'$ is a bounded spread isomorphism, then $\omega \iota^{-1}$ is an admissible state on $\ql{A}'$, and $c_-(\omega \iota^{-1}) = c_-(\omega)$. Because of these two properties, it is enough to show that for any admissible state on $\Mat(\ZZ)$, its $c_-$ vanishes.

Let now $\omega$ be an admissible state on $\Mat(\ZZ)$. As in Eq.~(\ref{eq:Nsplit}), we have $\cstar{M} = \cstar{M}_{\leq -r} \otimes \cstar{M}_{(-r,r)} \otimes \cstar{M}_{\geq r}$ for $r$ large enough, where $\cstar{M}_{(-r,r)}$ is a type I factor. Let $\varphi = \varphi_L \otimes \varphi_0 \otimes \varphi_R$ be a product of faithful normal states with $\varphi_0 = \Tr(\rho \, \cdot \,)$. Then Eq.~(\ref{eq:modularflowfactorization}) holds for
\beq
\alpha_t = \sigma^{(\varphi_L)}_t \otimes \Id \otimes \Id, \qquad \beta_t = \Id \otimes \Id \otimes \sigma^{(\varphi_R)}_t, \qquad u_t = \bigl( \Delta^{it}_{\varphi|\omega} \Delta^{-it}_{\omega} \bigr)^* \rho^{it} .
\eeq
The chain rule in Eq.~(\ref{eq:chainrule}) for the states $\phi = \omega \beta^{-1}_t$, $\psi = \varphi$ and $\omega$ gives
\beq \label{eq:chainruleproduct}
\bigl( \Delta^{it}_{\omega \beta^{-1}_t|\omega} \Delta^{-it}_{\omega} \bigr) = \bigl( \Delta^{it}_{\omega \beta^{-1}_t|\varphi} \Delta^{-it}_{\varphi} \bigr) \, \bigl( \Delta^{it}_{\varphi|\omega} \Delta^{-it}_{\omega} \bigr) = \bigl( \Delta^{it}_{\omega \beta^{-1}_t|\varphi} \Delta^{-it}_{\varphi} \bigr) \, \rho^{it} u_t^*.
\eeq
Since $\varphi \beta^{-1}_t = \varphi$ and $\beta_t(\rho) = \rho$, by the covariance and the chain rule of the Connes cocycle, we have
\beq
\begin{aligned}
\bigl( \Delta^{it}_{\omega \beta^{-1}_t|\varphi} \Delta^{-it}_{\varphi} \bigr) &= \bigl( \Delta^{it}_{\omega \beta^{-1}_t|\varphi \beta^{-1}_t} \Delta^{-it}_{\varphi \beta^{-1}_t} \bigr) = \beta_t \bigl( \Delta^{it}_{\omega|\varphi} \Delta^{-it}_{\varphi} \bigr) \\
&= \beta_t \bigl( \bigl( \Delta^{it}_{\varphi|\omega} \Delta^{-it}_{\omega} \bigr)^* \bigr) = \beta_t(u_t \rho^{-it}) = \beta_t(u_t) \, \rho^{-it} .
\end{aligned}
\eeq
Therefore, $\bigl( \Delta^{it}_{\omega \beta^{-1}_t|\omega} \Delta^{-it}_{\omega} \bigr) = \beta_t(u_t) \, u_t^*$, that implies $v(t,t) = 1$ and $c_-(\omega) = 0$.
\end{proof}

\section{Conformal nets} \label{sec:nets}

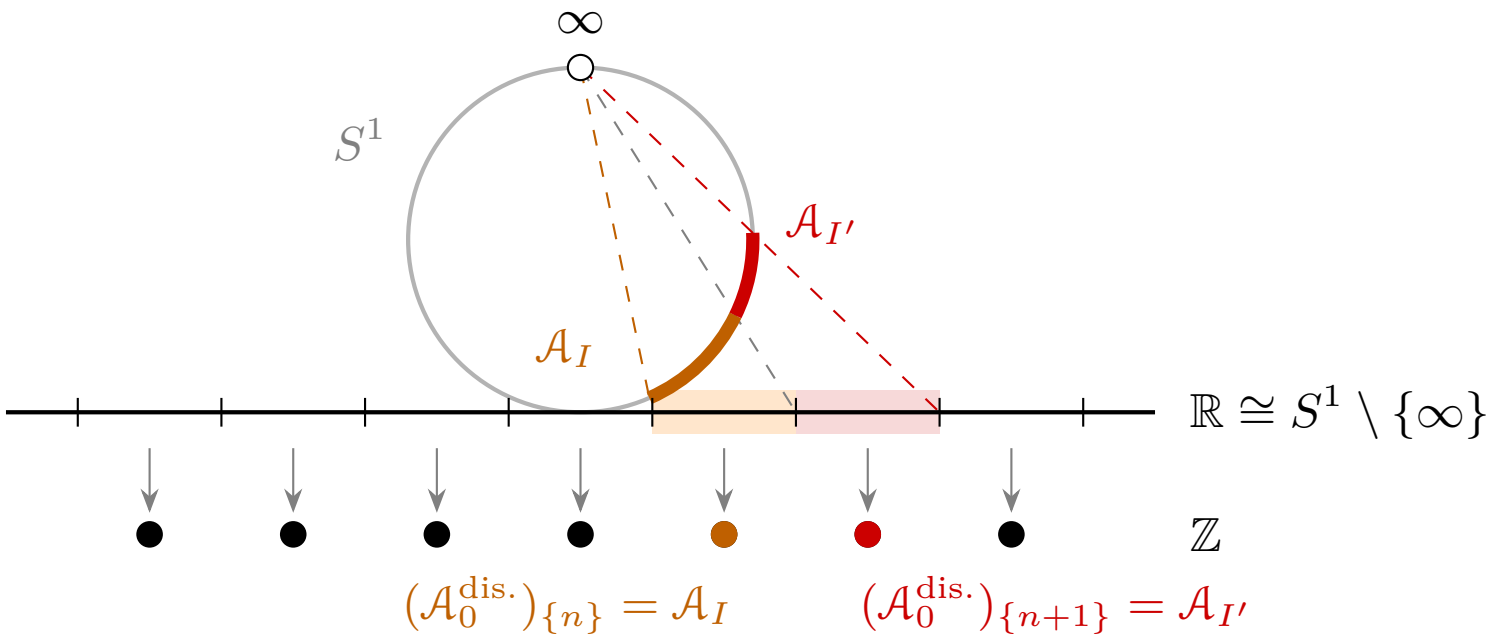
\begin{figure}[ht]
\centering
\begin{tikzpicture}[scale=0.95, font=\footnotesize, site/.style={circle, fill=black, inner sep=0pt, minimum size=5pt}]
\coordinate (N) at (0,2.4);
\path (-6.7,0) -- (6.7,0);
\draw[gray!60, thick] (0,1.2) circle (1.2);
\fill[orange!20] (0.5,-0.15) rectangle (1.5,0.15);
\fill[emphcolor!15] (1.5,-0.15) rectangle (2.5,0.15);
\draw[orange!75!black, dashed] (N) -- (0.5,0);
\draw[gray, dashed] (N) -- (1.5,0);
\draw[emphcolor, dashed] (N) -- (2.5,0);
\draw[orange!75!black, line width=2.5pt] ($(0,1.2)+(-66.47:1.2)$) arc (-66.47:-25.99:1.2);
\draw[emphcolor, line width=2.5pt] ($(0,1.2)+(-25.99:1.2)$) arc (-25.99:2.34:1.2);
\node[orange!75!black, anchor=east] at (0.25,0.45) {$\ql{A}_I$};
\node[emphcolor, anchor=west] at ($(0,1.2)+(5:1.3)$) {$\ql{A}_{I'}$};
\filldraw[fill=white, draw=black] (N) circle (2.5pt);
\node[anchor=south] at (0,2.5) {$\infty$};
\node[gray, anchor=east] at (-1.2,1.9) {$S^1$};
\draw[thick] (-4,0) -- (4,0);
\foreach \n in {-3,...,4} \draw (\n-0.5,-0.1) -- (\n-0.5,0.1);
\node[anchor=west] at (4.1,0) {$\RR \cong S^1 \setminus \{\infty\}$};
\foreach \n in {-3,...,3} {
  \draw[-{Stealth[length=1.6mm]}, gray] (\n,-0.25) -- (\n,-0.7);
  \node[site] at (\n,-0.85) {};
}
\node[site, fill=orange!75!black] at (1,-0.85) {};
\node[site, fill=emphcolor] at (2,-0.85) {};
\node[anchor=west] at (4.1,-0.85) {$\ZZ$};
\node[orange!75!black, anchor=north east] at (1.2,-1.0) {$(\ql{A}^{\text{dis.}}_0)_{\{n\}} = \ql{A}_I$};
\node[emphcolor, anchor=north west] at (1.8,-1.0) {$(\ql{A}^{\text{dis.}}_0)_{\{n+1\}} = \ql{A}_{I'}$};
\end{tikzpicture}
\caption{The stereographic projection and the discretization $\ql{A}^{\text{dis.}}_0$ (not to scale). The intervals $I$ and $I^{\prime}$ of $S^1$ are projected to $[n-\frac{1}{2},n+\frac{1}{2})$ and $[n+\frac{1}{2},n+\frac{3}{2})$.}
\label{fig:stereographic}
\end{figure}

Let us now compute the phase factor $v(t,t)$ for quasi-local algebras of conformal nets. We use the same definition of a conformal net as in \cite{JST}, which follows \cite{MorinelliTanimotoWeiner2018ConformalCovarianceSplit, LongoXu2004TopologicalSectorsDichotomy, KawahigashiLongoMuger2001MultiIntervalSubfactors}. For a conformal net $\ql{A}$ on $S^1$ with the vacuum vector $\Omega \in \hilb{H}$, we denote by $\ql{A}_0$ the quasi-local algebra over $\RR$ obtained by the stereographic projection $\theta \mapsto \cot(\theta/2)$, and by $\ql{A}^{\text{dis.}}_0$ its discretization (see Fig.~(\ref{fig:stereographic})).

Let $\ql{A}$ be a conformal net with central charge $c$. As an admissible state on $\ql{A}$ we will use the {\it thermal} state $\omega$ which can be defined as follows. Let $\pi:\ql{A}_0 \to B(\hilb{H})$ be the vacuum representation. By \cite[Proposition~2.4]{CamassaLongoTanimotoWeiner2012}, there is a locally normal representation $\tilde{\pi}: \ql{A}_0 \to B(\hilb{H})$ that maps $(\ql{A}_0)_{[x_1,x_2]}$ to $\pi\l (\ql{A}_0)_{[e^{2 \pi x_1}, e^{2 \pi x_2}]} \r$ for any bounded interval $[x_1,x_2] \subset \RR$.\footnote{This representation effectively maps the algebra on a line to the algebra on a half-line that corresponds to the Rindler wedge.} The thermal state is given by $\omega(a) = \lal \Omega, \tilde{\pi}(a) \Omega \ral$, $a \in \ql{A}_0$. The von Neumann algebra $\cstar{M} = \tilde{\pi}(\ql{A}_0)''$ is the algebra $\ql{A}_{(0,\pi)}$ of the half-circle $0 < \theta < \pi$, and by the Bisognano--Wichmann property \cite[Theorem~2.3]{BrunettiGuidoLongo1993} the modular flow $\sigma^{(\omega)}_t$ acts on $\cstar{M}$ as the translation $x \mapsto x + t$. Thus, $\omega$ can be thought of as a thermal state at temperature $T=1$.

\begin{prop} \label{prop:netphase}
Let $\ql{A}$ be a conformal net with central charge $c$. For any $r > 0$, the modular flow $\sigma^{(\omega)}_t$ of the thermal state $\omega$ admits a factorization as in Eq.~(\ref{eq:modularflowfactorization}), for which the unitary in Eq.~(\ref{eq:vdef}) satisfies
\beq \label{eq:netphase}
v(t,t) = e^{2 \pi i \frac{c}{24} t^2}, \qquad t \in \RR .
\eeq
\end{prop}
\begin{proof}
Let us use the coordinate $x = \cot(\theta/2)$ on $S^1$, so that $\cstar{M}$ is the algebra of the half-line $x > 0$, the modular flow $\sigma^{(\omega)}_t$ is $x \mapsto e^{2 \pi t} x$, and $\cstar{M}_{(-\infty,-r]}$, $\cstar{M}_{[r,\infty)}$ are the algebras of the intervals $(0,e^{-2 \pi r}]$, $[e^{2 \pi r},\infty)$, respectively. For a smooth vector field $\xi = \xi(x) \p_x$ on $S^1$, let $T(\xi)$ be the self-adjoint operator implementing its flow normalized by $\lal \Omega, T(\xi) \Omega \ral = 0$ \cite{GoodmanWallach1985}. The unitary operator $e^{i t T(\xi)}$ implements the automorphism corresponding to the diffeomorphism $f_t$ obtained by time $t$ evolution with respect to $\xi$. If $g_t$ is this diffeomorphism for the vector field $\eta = \eta(x) \p_x$, then by the Virasoro algebra, we have
\beq \label{eq:Tschwarzian}
e^{i t T(\eta)} \, T(\xi) \, e^{- i t T(\eta)} = T(g_{t*} \xi) + \frac{c}{24 \pi} \int_{\RR} \{g_t ; x\} \, \xi(x) \, dx, \qquad \{g ; x\} = \Bigl( \frac{g''}{g'} \Bigr)' - \frac{1}{2} \Bigl( \frac{g''}{g'} \Bigr)^2 .
\eeq

\begin{figure}[ht]
\centering
\begin{tikzpicture}[font=\footnotesize, declare function={
  cut(\u) = (\u <= 0 ? 0 : (\u >= 1 ? 1 : \u*\u*(3-2*\u)));
  fxi(\t) = -sin(\t)*cut((45-abs(\t-180))/32);
  fet(\t) = -sin(\t)*(cut((45-\t)/32) + cut((\t-315)/32));
  fze(\t) = (\t < 180 ? -sin(\t) : fxi(\t)+fet(\t));}]
\def\R{1.4}
\def\H{0.7}
\foreach \X/\l/\f/\c in {0/\xi/fxi/blue!65!black, 5.3/\eta/fet/teal!70!black, 10.6/\zeta/fze/violet!80!black} {
  \begin{scope}[xshift=\X cm]
  \fill[\c!20, even odd rule] (0,0) circle (\R)
    plot[domain=0:360, samples=181] ({90-\x}:{\R+\H*\f(\x)}) -- cycle;
  \draw[gray] (0,0) circle (\R);
  \draw[\c, line width=1.1pt] plot[domain=0:360, samples=181] ({90-\x}:{\R+\H*\f(\x)}) -- cycle;
  \foreach \t/\n/\a in {45/e^{2 \pi r}/west, 135/e^{-2 \pi r}/west, 225/-e^{-2 \pi r}/east, 315/-e^{2 \pi r}/east}
    \draw (90-\t:\R-0.07) -- (90-\t:\R+0.07) node[anchor=\a] {$\n$};
  \fill (0,\R) circle (1.5pt) node[above=2pt] {$\infty$};
  \fill (0,-\R) circle (1.5pt) node[below=2pt] {$0$};
  \node at (-0.35,0) {$\tilde{\l}(\theta)$};
  \end{scope}}
\end{tikzpicture}
\caption{The vector fields $\xi = \tilde{\xi}(\theta) \p_{\theta}$, $\eta = \tilde{\eta}(\theta) \p_{\theta}$ and $\zeta = \tilde{\zeta}(\theta) \p_{\theta}$ in the coordinate $\theta$. The functions $\tilde{\xi}(\theta)$, $\tilde{\eta}(\theta)$ and $\tilde{\zeta}(\theta)$ are plotted over $S^1$, with positive values outside of the circle and negative values inside. The points of $S^1$ are labeled by $x = \cot(\theta/2)$.}
\label{fig:vectorfields}
\end{figure}
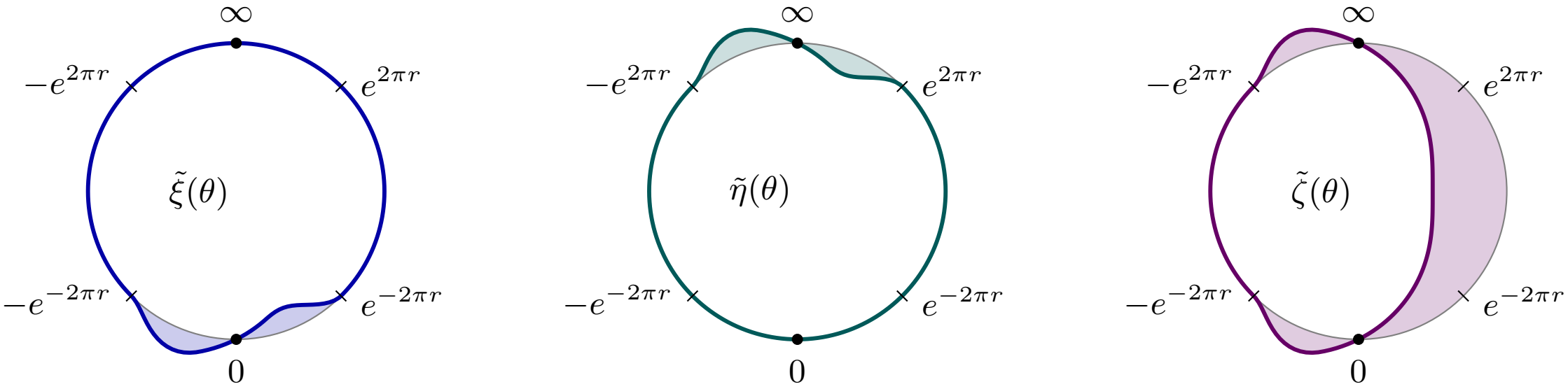

Let $\xi$ and $\eta$ be smooth vector fields on $S^1$ such that $\xi(x) = 2 \pi x$ near $x = 0$, $\xi(x) = 0$ for $|x| \geq e^{-2 \pi r}$, $\eta(x) = 2 \pi x$ near $x = \infty$, $\eta(x) = 0$ for $|x| \leq e^{2 \pi r}$. Let $\zeta(x) = 2 \pi x$ for $x > 0$ and $\zeta(x) = \xi(x) + \eta(x)$ for $x < 0$ (see Fig.~(\ref{fig:vectorfields})). Then Eq.~(\ref{eq:modularflowfactorization}) holds for
\beq
\alpha_t = \Ad_{e^{i t T(\xi)}}, \qquad \beta_t = \Ad_{e^{i t T(\eta)}}, \qquad u_t = e^{i t T(\zeta)} e^{- i t T(\xi + \eta)} \in \cstar{M}.
\eeq
Let $g_t$ be the time $t$ diffeomorphism generated by $\eta$ and $\psi_t = \omega \beta^{-1}_t$. Since $\alpha_t$, $\beta_t$ are commuting flows, as in the proof of Proposition \ref{prop:continuation}, we have $v(t,s) = e^{2 \pi i \frac{c_-}{24} t s}$ for some $c_- \in \RR$. The function in Eq.~(\ref{eq:Fdef}) is
\beq
F_t(s) = e^{2 \pi i \frac{c_-}{24} t s} \, \lal \Omega, \Delta^{-is}_{\psi_t|\omega} \Omega \ral .
\eeq
On the other hand, we have
\beq
F_t(s) = \lal \Omega, e^{i s T(\zeta)} \, e^{i t T(\eta)} \, e^{- i s T(\zeta)} \, e^{- i t T(\eta)} \, \Omega \ral .
\eeq
Comparing the derivatives at $s = 0$, we get
\beq
\begin{aligned}
2 \pi \frac{c_-}{24} t - \lal \Omega, \log \Delta_{\psi_t|\omega} \, \Omega \ral &= - \lal \Omega, e^{i t T(\eta)} \, T(\zeta) \, e^{- i t T(\eta)} \, \Omega \ral = - \frac{c}{24 \pi} \int_{\RR} \{g_t ; x\} \, \zeta(x) \, dx \\
&= \frac{c}{24 \pi} \Bigl( 4 \pi^2 t + \pi \int_0^{\infty} x \Bigl( \frac{g''_t}{g'_t} \Bigr)^2 dx - \int_{-\infty}^0 \{g_t ; x\} \, \eta(x) \, dx \Bigr) \\
&= \frac{c}{24 \pi} \Bigl( 4 \pi^2 t + \pi \int_0^{\infty} x \Bigl( \frac{g''_t}{g'_t} \Bigr)^2 dx - 2 \pi^2 t \Bigr) \\
&= 2 \pi \frac{c}{24} t + \frac{c}{24} \int_0^{\infty} x \Bigl( \frac{g''_t}{g'_t} \Bigr)^2 dx ,
\end{aligned}
\eeq
where we have used
\beq
\int_0^{\infty} \{g_t ; x\} \, 2 \pi x \, dx = - 2 \pi \int_0^{\infty} \frac{g''_t}{g'_t} \, dx - \pi \int_0^{\infty} x \Bigl( \frac{g''_t}{g'_t} \Bigr)^2 dx = - 4 \pi^2 t - \pi \int_0^{\infty} x \Bigl( \frac{g''_t}{g'_t} \Bigr)^2 dx .
\eeq
The relative entropy $- \lal \Omega, \log \Delta_{\psi_t|\omega} \, \Omega \ral$ of $\omega$ and $\psi_t$ and the last integral are non-negative and vanish at $t = 0$, so their derivatives at $t = 0$ are zero. Therefore, $c_- = c$.
\end{proof}

If $\ql{A}$ is holomorphic, then $\ql{A}^{\text{dis.}}_0$ is invertible \cite[Corollary~8.5]{JST}, and the computation above determines its chiral central charge.

\begin{prop} \label{prop:cft}
Let $\ql{A}$ be a holomorphic conformal net with central charge $c$. Then $c_-(\ql{A}^{\text{dis.}}_0) = c$. In particular, if $c \neq 0$, then $\ql{A}^{\text{dis.}}_0$ is not bounded spread isomorphic to $\Mat(\ZZ)$.
\end{prop}
\begin{proof}
Let us show that the thermal state $\omega$ is admissible. The von Neumann algebra $\cstar{M}$ is a factor, and $\Omega$ is cyclic and separating for $\cstar{M}$ by the Reeh--Schlieder property. For $m > 0$, the half-lines $x \leq -m$ and $x \geq m$ correspond to the intervals $(0, e^{-2 \pi m}]$ and $[e^{2 \pi m},\infty)$ in the coordinate $\cot(\theta/2)$, i.e. to intervals of $S^1$ with disjoint closures. By the split property \cite{MorinelliTanimotoWeiner2018ConformalCovarianceSplit}, there is a type I factor $\cstar{R}$ with $\cstar{M}_{(-\infty,-m]} \subset \cstar{R} \subset \cstar{M}_{[m,\infty)}'$. Hence, $\hilb{H} = \hilb{K} \otimes \hilb{K}'$ with $\cstar{R} = B(\hilb{K}) \otimes 1$, and any product vector $\Psi \in \hilb{K} \otimes \hilb{K}'$ satisfies Eq.~(\ref{eq:nocorrelations}). Tensoring with $\Mat(\ZZ)$ in a faithful product state does not change $v(t,t)$. Thus, we can use $\omega$ and the factorization from Proposition \ref{prop:netphase} to compute $c_-(\ql{A}^{\text{dis.}}_0)$. By Eq.~(\ref{eq:netphase}), we have $c_-(\ql{A}^{\text{dis.}}_0) = c$.
\end{proof}

\emergencystretch=1.5em
\printbibliography

\end{document}